\documentclass[aps,prmaterials,reprint,superscriptaddress,nofootinbib,floatfix]{revtex4-2}

\usepackage[utf8]{inputenc}
\usepackage[T1]{fontenc}
\usepackage{lmodern}
\usepackage{amsmath}
\usepackage{graphicx}
\usepackage{textcomp}
\usepackage{float}
\usepackage[colorlinks=true,linkcolor=blue,citecolor=blue,urlcolor=blue]{hyperref}
\makeatletter\g@addto@macro{\UrlBreaks}{\do\_\do\-\do\.}\makeatother
\usepackage{orcidlink}

\newcommand{\nSet}{55}
\newcommand{\nDfive}{21}
\newcommand{\nIr}{6}
\newcommand{\nRh}{12}
\newcommand{\nRu}{3}
\newcommand{\nCo}{34}
\newcommand{\nCoEdge}{25}
\newcommand{\nCoCorner}{9}

\newcommand{\gateMax}{0.13}

\newcommand{\nUndet}{6}
\newcommand{\CoEdgeLe}{16}
\newcommand{\CoEdgeDet}{18}

\newcommand{\ctiFit}{0.07}

\newcommand{\ctiC}{0.27}

\newcommand{\fNaTeg}{0.07}

\newcommand{\JKox}{2.53}

\newcommand{\baPar}{$-$5.4}
\newcommand{\baPerp}{15.8}

\newcommand{\cornerFkMax}{0.01}
\newcommand{\nLowEone}{21}
\newcommand{\lamIrLo}{0.386}
\newcommand{\lamIrHi}{0.392}

\newcommand{\lamRhLo}{0.106}
\newcommand{\lamRhHi}{0.126}

\newcommand{\gateCo}{2}
\newcommand{\bridgeGate}{0.045}
\newcommand{\cwStart}{60}
\newcommand{\dThIL}{45}

\newcommand{\errSocMin}{$-$0.1}
\newcommand{\errSocMax}{1.9}
\newcommand{\errDsoc}{0.8}

\newcommand{\dimAng}{80}
\newcommand{\gapSocLo}{0.4}
\newcommand{\gapSocHi}{1.1}
\newcommand{\gapNLR}{0.49}

\newcommand{\dAngFmZz}{0.2}
\newcommand{\fRuCao}{0.66}

\newcommand{\fRuRlx}{0.88}
\newcommand{\fRuJohn}{0.53}

\newcommand{\fNLR}{0.94}

\newcommand{\angNLR}{98.3}
\newcommand{\KNLR}{$-$12.0}
\newcommand{\GpNLR}{$-$2.4}
\newcommand{\jwNLR}{0.99}
\newcommand{\nRlxK}{21}
\newcommand{\nRlxHalf}{14}

\newcommand{\angPosMaxR}{98.3}
\newcommand{\angNegMinR}{94.8}
\newcommand{\nHopR}{21}

\newcommand{\tThreeZero}{97}

\newcommand{\errRuRlx}{1.2}
\newcommand{\errNaRlx}{2.0}
\newcommand{\errPbeMax}{2.9}
\newcommand{\dNaIrRlx}{0.04}

\newcommand{\fKMgRlx}{0.89}

\newcommand{\jwAgRh}{0.96}
\newcommand{\fNLRsix}{0.84}

\newcommand{\fRuCaoSix}{0.55}
\newcommand{\fRuRlxSix}{0.83}
\newcommand{\JthrNLRtwo}{0.5}
\newcommand{\JthrNLRsix}{2.8}
\newcommand{\JthrKMgSix}{4}
\newcommand{\fKMgSix}{0.55}
\newcommand{\thNaIrTwo}{69}
\newcommand{\thNaIrSix}{$-$16}
\newcommand{\thNaIrMeas}{$-$125}
\newcommand{\JJcoMis}{0.4}
\newcommand{\EantiLo}{0.55}
\newcommand{\EantiHi}{0.58}
\newcommand{\phLow}{4.7}
\newcommand{\fzSoc}{33}
\newcommand{\tcNLR}{0.13}
\newcommand{\WpNLR}{$-$0.18}

\newcommand{\tcRuCao}{0.07}

\newcommand{\tcRuRlx}{0.12}

\newcommand{\tcNaIr}{0.10}

\newcommand{\facNLR}{eight}
\newcommand{\facRuCao}{fourteen}
\newcommand{\nNet}{773}
\newcommand{\nNetOxi}{432}
\newcommand{\nNetClean}{193}
\newcommand{\nNetMom}{76}
\newcommand{\nNetNoMom}{117}
\newcommand{\nNetNoMomZero}{114}
\newcommand{\angNaRh}{100.4}
\newcommand{\GamNaRh}{$-$6.1}
\newcommand{\angNaIrR}{100.4}

\newcommand{\angNaLiIr}{98.2}

\newcommand{\GamNLR}{$-$1.4}
\newcommand{\fracAnti}{6}
\newcommand{\fKordC}{0.85}
\newcommand{\fKantiC}{0.79}
\newcommand{\angLN}{0.3}
\newcommand{\GpOrdC}{$-$1.4}
\newcommand{\GpLN}{$-$2.3}
\newcommand{\GamLN}{$-$1.1}
\newcommand{\JthrOrdC}{0.5}
\newcommand{\JthrAntiC}{0.8}
\newcommand{\antiFactor}{four}

\newcommand{\nCountedR}{15}
\newcommand{\valCounts}{8 agree and 7 disagree}

\newcommand{\fK}{f_K}
\newcommand{\jhalf}{$j_\mathrm{eff}=1/2$}
\newcommand{\RuCl}{$\alpha$-RuCl$_3$}
\newcommand{\NaIr}{$\alpha$-Na$_2$IrO$_3$}
\newcommand{\NLR}{Na$_3$Li(RhO$_3$)$_2$}

\newcommand{\bochum}{Research Center Future Energy Materials and Systems of the University Alliance Ruhr and Interdisciplinary Centre for Advanced Materials Simulation (ICAMS), Ruhr University Bochum, Universit\"atsstra\ss{}e 150, D-44801 Bochum, Germany}
\newcommand{\faculty}{Faculty of Physics and Astronomy, Ruhr University Bochum, Universit\"atsstra\ss e 150, D-44801 Bochum, Germany}
\newcommand{\ETSF}{European Theoretical Spectroscopy Facility (ETSF)}

\begin{document}

\title{Exchange couplings of honeycomb Kitaev candidates from first principles: the role of the bridge angle}

\author{Nicolas Tancogne-Dejean\,\orcidlink{0000-0003-1383-4824}}
\email{nicolas.tancogne-dejean@rub.de}
\affiliation{\bochum}
\affiliation{\faculty}
\affiliation{\ETSF}
\author{Paulo R. Pires\,\orcidlink{0009-0005-7598-4862}}
\affiliation{\bochum}
\author{Miguel A. L. Marques\,\orcidlink{0000-0003-0170-8222}}
\email{miguel.marques@rub.de}
\affiliation{\bochum}
\author{Silvana Botti\,\orcidlink{0000-0002-4920-2370}}
\email{silvana.botti@rub.de}
\affiliation{\bochum}
\affiliation{\faculty}

\begin{abstract}
In the Kitaev model, bond-dependent Ising couplings between spins 1/2 on a honeycomb lattice lead to a quantum spin
liquid. Up to now, every candidate material studied in this context orders magnetically, because other exchange
couplings compete with the Kitaev coupling $K$. We computed the exchange couplings of \nSet{} honeycomb and
hyperhoneycomb compounds of Ir$^{4+}$, Rh$^{4+}$, Ru$^{3+}$ and Co$^{2+}$ that lie on or close to the convex hull of the
Alexandria database. We used Wannier models of density-functional calculations and exact diagonalization of small
clusters to compute the effective electronic parameters of these materials.
In the d$^5$ compounds, we found that the off-diagonal coupling $\Gamma$ is positive when the metal--ligand--metal bridge
angle is small, and negative when it is larger than about 98\textdegree. The sign change comes from the hopping between
the $xy$ orbitals of neighbouring ions, which changes sign near 97\textdegree. Incorporating lithium in the honeycomb layer of
Na$_2$IrO$_3$ and Na$_2$RhO$_3$ closes the bridge angle by about 2\textdegree{} and brings $\Gamma$ close to zero. The resulting
rhodate \NLR, which lies on the convex hull but has not yet been synthesized, is a Mott insulator with \jhalf{} moments.
Exchanging its Li and Na costs \EantiLo\,eV per pair, and the antisites that form at equilibrium
change the couplings little. The Kitaev fraction of \NLR, the share of $K$ in the couplings, is \fNLRsix{}
with six-site clusters, against \fRuCaoSix{} for \RuCl{} in its measured structure. Exact diagonalization on 24 sites gives both
compounds a zigzag ground state, but \NLR{} has a considerably more robust spin liquid phase. Finally, in the edge-sharing cobaltates the exchange through the ligands makes the Heisenberg coupling
ferromagnetic and larger than $K$.
\end{abstract}

\maketitle

\section{Introduction}

In 2006 Kitaev solved exactly a model of spins 1/2 on the honeycomb lattice in which each bond couples only one spin
component, $x$, $y$ or $z$, according to its direction~\cite{Kitaev2006}. Its ground state is a quantum spin liquid
with fractionalized excitations. Jackeli and Khaliullin showed that this bond-dependent coupling can appear in Mott
insulators with strong spin-orbit coupling~\cite{Jackeli2009}. In a low-spin d$^5$ ion such as Ir$^{4+}$ or Ru$^{3+}$
in an octahedron of ligands, spin-orbit coupling splits the $t_{2g}$ levels, and the single hole occupies a Kramers
doublet with an effective angular momentum \jhalf. When two such octahedra share an edge with a metal--ligand--metal
angle of 90\textdegree, the isotropic exchange between the two pseudospins cancels, and an Ising coupling $K$ remains.
Since then the iridates Na$_2$IrO$_3$ and Li$_2$IrO$_3$ and the ruthenium halide \RuCl{} have been studied as Kitaev
materials~\cite{Takagi2019,Winter2017,Hermanns2018,Trebst2022}, and high-spin d$^7$ cobaltates were proposed as a
second family~\cite{LiuKhaliullin2018,Sano2018}.

\begin{figure*}
\includegraphics[width=\textwidth]{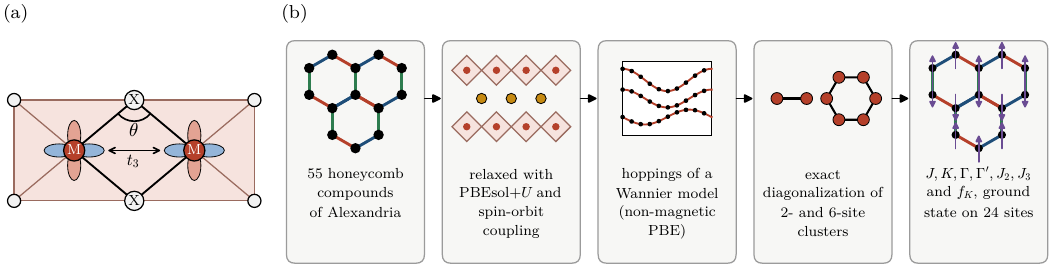}
\caption{\label{fig:workflow}(a) Two edge-sharing MX$_6$ octahedra seen along the normal of the plane that holds the two
metal ions M and the two shared ligands X. The bridge angle $\theta$ is the M--X--M angle at the shared ligands. The
lobes are the $xy$ orbitals of the two metal ions (opposite signs in blue and red). The hopping $t_3$ between them has a
direct part across the shared edge and a part through the ligands. (b) Calculation of the couplings. In the first and
last icons the bonds of the honeycomb are coloured by their type, $x$, $y$ or $z$, and the arrows show zigzag order.}
\end{figure*}

However, up to now, every candidate compound studied in this context orders magnetically. The compounds \NaIr{} and
\RuCl, for instance, order in a zigzag pattern~\cite{Ye2012,Johnson2015}. The reason is that the symmetry of a real bond allows
other couplings besides $K$~\cite{Rau2014,Chaloupka2013,Rau2016}. For a bond of type $\gamma$, where $\alpha$ and
$\beta$ are the two other spin components, the exchange reads
\begin{equation}
\begin{split}
H_{ij} = {}& J\,\mathbf{S}_i\cdot\mathbf{S}_j + K S_i^\gamma S_j^\gamma
+ \Gamma\,(S_i^\alpha S_j^\beta + S_i^\beta S_j^\alpha) \\
& + \Gamma'\,(S_i^\alpha S_j^\gamma + S_i^\gamma S_j^\alpha + S_i^\beta S_j^\gamma + S_i^\gamma S_j^\beta),
\end{split}
\label{eq:h}
\end{equation}
where $J$ is the Heisenberg coupling and $\Gamma$ and $\Gamma'$ are symmetric off-diagonal couplings. Heisenberg
couplings $J_2$ and $J_3$ between second and third neighbours complete the model. These couplings depend on the
geometry of the bond, above all on the bridge angle $\theta$, the metal--ligand--metal angle at the two ligands that the
octahedra share (see Fig.~\ref{fig:workflow}a). This angle is 90\textdegree{} in the model of Jackeli and Khaliullin~\cite{Jackeli2009}, and
between 94\textdegree{} and 103\textdegree{} in the d$^5$ compounds considered in this work.

We measure how close a compound comes to the Kitaev model by its Kitaev fraction,
\begin{equation}
\fK = \frac{\langle K^2\rangle}{\langle J^2\rangle + \langle K^2\rangle + \langle\Gamma^2\rangle +
\langle\Gamma'^2\rangle + \langle J_2^2\rangle + \langle J_3^2\rangle},
\label{eq:fk}
\end{equation}
the share of $K^2$ in the sum of the squared couplings, with the squares averaged over the bonds. It is 1 for the
Kitaev model and 0 when $K$ vanishes. The Kitaev fraction ignores the signs of the couplings and the quantum
fluctuations, which together decide the ground state. We use Eq.~\ref{eq:fk} to rank the compounds, and we solve the spin
model for the best of them.

The couplings of Eq.~(\ref{eq:h}) have been computed for single compounds with quantum chemistry on two-site
clusters~\cite{Katukuri2014}, with perturbation theory on Wannier hoppings~\cite{KimKee2016,Eichstaedt2019}, and by exact
diagonalization of small clusters~\cite{Winter2016,Riedl2019}. For \RuCl{} the published models still differ in the
size of $K$ and in the sign of $\Gamma'$~\cite{Maksimov2020,Laurell2020}, in part because the couplings depend on the
crystal structure used in the calculation~\cite{KimKee2016}. For the cobaltates, Liu and Khaliullin and Sano
\emph{et~al.} predicted that the exchange paths through the $e_g$ orbitals cancel the couplings other than
$K$~\cite{LiuKhaliullin2018,Sano2018}, but a trigonal crystal field brings them back~\cite{Liu2020}. A model fitted to
the thermodynamics of Na$_2$Co$_2$TeO$_6$ has a dominant Kitaev coupling~\cite{Li2026}, while quantum-chemical
calculations find $K$ weaker than $J$ in Na$_3$Co$_2$SbO$_6$~\cite{Bhattacharyya2026}. Other first-principles studies
treat one compound or a few, such as CoTiO$_3$, BaCo$_2$(PO$_4$)$_2$ and
BaCo$_2$(AsO$_4$)$_2$~\cite{Das2021,Liu2023,Maksimov2022}, other cobaltates~\cite{Pandey2022}, Li$_2$RhO$_3$ under
pressure~\cite{Shen2025}, Ag$_3$LiRh$_2$O$_6$~\cite{Insuasti2026}, \RuCl{} under strain~\cite{Noh2026} and the iridates
under pressure~\cite{Yadav2018}. Each of these studies uses its own code and parameters, so their results are hard to
compare. Surveys over many compounds exist only for $f$ electrons~\cite{Jang2020,Jang2024}.

Databases of density-functional calculations, such as the Materials Project~\cite{Jain2013},
OQMD~\cite{Saal2013,Kirklin2015}, AFLOW~\cite{Curtarolo2012} and Alexandria~\cite{Schmidt2024,Cavignac2026}, contain
many honeycomb compounds that have never been studied as magnets. A search of the Materials Project database~\cite{Jain2013} recently
identified honeycomb and hyperhoneycomb materials, however without computing their
exchange~\cite{Rouquette2026}. To the best of our knowledge, the bond-dependent couplings have not been systematically computed with
one method for the honeycomb compounds of a database.

In this work we compute $J$, $K$, $\Gamma$, $\Gamma'$, $J_2$ and $J_3$ for \nSet{} honeycomb and hyperhoneycomb
compounds of low-spin d$^5$ and high-spin Co$^{2+}$ ions on or close to the convex hull of Alexandria. We follow the
method of Winter \emph{et~al.}~\cite{Winter2016,Winter2022} that consists in building Wannier models of
density-functional calculations and performing exact diagonalization of small clusters. We relate the couplings to the
geometry of the bond, examine the compounds that have not been studied as magnets, and solve the spin model of the most
promising one.

\section{Results}

\subsection{Compounds and structures}

Figure~\ref{fig:workflow}b shows how we compute the couplings, from the structures of Alexandria to the ground state of
the spin model. Within 30\,meV/atom of the convex hull, Alexandria has \nNet{} compositions in which Ir, Rh, Ru or Co
ions sit in octahedra that form a honeycomb or a hyperhoneycomb net. In most of them the metal ion does not have the
electron count of a Kitaev magnet. Rh$^{3+}$ and Ir$^{3+}$, for instance, are d$^6$ ions without a moment. The magnetic
moment of the PBE calculations selects \nNetMom{} compositions with a low-spin d$^5$ or a high-spin d$^7$ ion
(see Sec.~\ref{sec:methods}). We removed the compounds with a second magnetic ion or an unclear charge state, and added two
polymorphs and three reference compounds with a measured magnetic order. The final set has \nSet{} compounds, \nDfive{} with
low-spin d$^5$ ions (\nIr{} of Ir, \nRh{} of Rh and \nRu{} of Ru) and \nCo{} with high-spin Co$^{2+}$. For most of
them neither a magnetic measurement nor exchange couplings have been published.

The couplings depend on the bridge angle, so the structures must be accurate to about a degree. PBE overestimates the
bridge angle by up to \errPbeMax\textdegree{} in the four compounds with refined structures that we used as a benchmark,
\NaIr~\cite{Choi2012}, \RuCl~\cite{Cao2016}, $\alpha$-Li$_2$IrO$_3$~\cite{Gretarsson2013} and
Li$_2$RhO$_3$~\cite{Todorova2011} (Table~\ref{tab:bench} of the Supplementary Information). We therefore relaxed the d$^5$
compounds with PBEsol, a Hubbard $U$ on the metal $d$ shell and spin-orbit coupling (Sec.~\ref{sec:methods}).
Spin-orbit coupling is also essential here. Without it, every functional we tried dimerizes $\alpha$-Li$_2$IrO$_3$, with pairs
of Ir ions at 2.6\,\AA{} and a bridge angle of \dimAng\textdegree. In that case the hole of the $t_{2g}$ shell occupies a
single orbital, and the orbitals of two neighbouring ions form a bond across the shared edge. Spin-orbit coupling
spreads the hole over the three $t_{2g}$ orbitals as a \jhalf{} state, and the honeycomb stays regular. With spin-orbit
coupling included, the bridge angles of the four benchmark compounds are within \errSocMin\textdegree{} to
+\errSocMax\textdegree{} of the measured ones, and all four are found to be insulators. The couplings in the PBE structures, for
comparison, are in Tables~\ref{tab:d5pbe} and~\ref{tab:sixpbe}.

\subsection{Couplings of the d$^5$ compounds}

\begin{figure}
\includegraphics[width=\columnwidth]{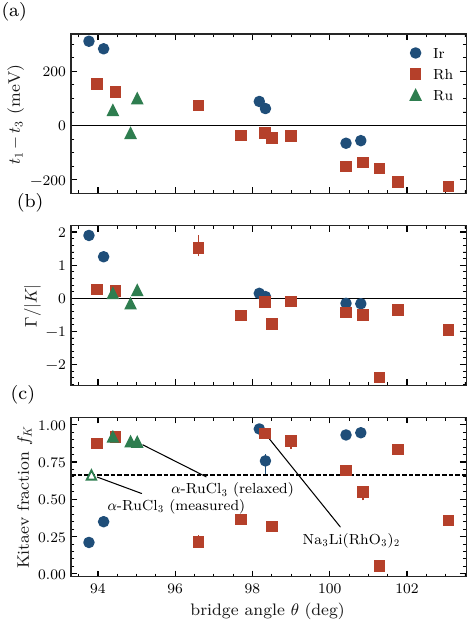}
\caption{\label{fig:trend}The d$^5$ compounds in their relaxed structures against the mean bridge angle $\theta$. (a)
Difference of the hoppings $t_1-t_3$, whose sign is the sign of $\Gamma$ in perturbation theory. (b) Off-diagonal
coupling $\Gamma$ relative to $|K|$. (c) Kitaev fraction. The dashed line is \RuCl{} in its measured structure. The
error bars cover the scan of $U$ and $J_H$.}
\end{figure}

Table~\ref{tab:d5} lists the couplings of the d$^5$ compounds in their relaxed structures, computed with two-site
clusters. The Kitaev coupling is ferromagnetic in all of them, and in \nRlxHalf{} of the \nRlxK{} compounds $K^2$ makes up
more than half of the sum in Eq.~(\ref{eq:fk}). The other couplings vary much more from compound to compound. The
off-diagonal coupling $\Gamma$, in particular, goes from large positive values at small bridge angles to negative values
at large ones (Fig.~\ref{fig:trend}b).

\begin{table*}
\caption{\label{tab:d5}Exchange couplings of the d$^5$ compounds in their relaxed structures, from two-site clusters, in meV (means over the nearest-neighbour bonds, and the isotropic second- and third-neighbour couplings). $\theta$ is the mean bridge angle, and the range of the Kitaev fraction $f_K$ covers the scan of $U$ and $J_H$. The dagger marks compounds without published magnetic measurement or exchange couplings.}
\begin{ruledtabular}
\begin{tabular}{lcrrrrrrc}
compound & $\theta$ (deg) & $J$ & $K$ & $\Gamma$ & $\Gamma'$ & $J_2$ & $J_3$ & $f_K$ \\ \hline
Na$_{3}$Li(IrO$_{3}$)$_{2}$ & 98.2 & $-$0.08 & $-$21.43 & 3.20 & $-$1.59 & $-$0.78 & 0.37 & 0.97 [0.97, 0.97] \\
$\beta$-Na$_{2}$IrO$_{3}$ & 100.8 & 0.72 & $-$27.86 & $-$4.60 & $-$3.66 & $-$0.81 & 0.48 & 0.95 [0.94, 0.95] \\
Na$_{3}$Li(RhO$_{3}$)$_{2}$$^\dagger$ & 98.3 & 0.25 & $-$11.98 & $-$1.39 & $-$2.37 & $-$0.72 & 0.49 & 0.94 [0.93, 0.95] \\
$\alpha$-Na$_{2}$IrO$_{3}$ & 100.4 & 2.44 & $-$28.51 & $-$4.39 & $-$5.65 & $-$1.08 & 1.28 & 0.93 [0.92, 0.94] \\
RuBr$_{3}$ & 94.4 & $-$0.82 & $-$12.86 & 1.87 & $-$3.05 & $-$0.57 & 0.97 & 0.92 [0.91, 0.93] \\
$\alpha$-Li$_{2}$RhO$_{3}$ & 94.5 & $-$0.43 & $-$10.20 & 2.27 & $-$1.73 & $-$0.57 & 0.75 & 0.92 [0.91, 0.93] \\
K$_{2}$Mg(RhO$_{3}$)$_{2}$$^\dagger$ & 99.0 & 2.20 & $-$8.16 & $-$0.78 & 1.12 & $-$0.61 & 0.72 & 0.89 [0.84, 0.92] \\
RuI$_{3}$ & 94.8 & 0.54 & $-$9.39 & $-$1.54 & $-$2.62 & $-$1.01 & 0.92 & 0.89 [0.86, 0.90] \\
$\alpha$-RuCl$_{3}$ & 95.0 & $-$1.54 & $-$15.57 & 3.72 & $-$3.86 & $-$0.39 & 0.83 & 0.88 [0.87, 0.90] \\
$\beta$-Li$_{2}$RhO$_{3}$$^\dagger$ & 94.0 & $-$0.95 & $-$8.64 & 2.31 & $-$1.28 & $-$0.46 & 0.43 & 0.87 [0.86, 0.89] \\
K$_{2}$Ca(RhO$_{3}$)$_{2}$$^\dagger$ & 101.8 & $-$1.93 & $-$21.67 & $-$7.80 & $-$4.92 & $-$0.72 & 2.07 & 0.83 [0.81, 0.85] \\
Ag$_{3}$LiIr$_{2}$O$_{6}$ & 98.3 & 4.63 & $-$11.92 & 0.61 & $-$4.72 & 1.14 & 0.31 & 0.76 [0.67, 0.80] \\
$\alpha$-Na$_{2}$RhO$_{3}$$^\dagger$ & 100.4 & $-$2.12 & $-$14.11 & $-$6.11 & $-$6.62 & $-$1.09 & 1.05 & 0.69 [0.68, 0.71] \\
$\beta$-Na$_{2}$RhO$_{3}$$^\dagger$ & 100.9 & $-$1.82 & $-$7.53 & $-$3.75 & $-$2.25 & $-$0.68 & 0.25 & 0.55 [0.49, 0.57] \\
Cu$_{3}$LiRh$_{2}$O$_{6}$$^\dagger$ & 97.7 & $-$0.94 & $-$2.82 & $-$1.45 & $-$3.09 & 1.00 & 0.47 & 0.37 [0.35, 0.37] \\
K$_{3}$Na(RhO$_{3}$)$_{2}$$^\dagger$ & 103.1 & $-$5.80 & $-$10.21 & $-$9.72 & $-$7.70 & $-$1.31 & 0.49 & 0.36 [0.35, 0.36] \\
$\alpha$-Li$_{2}$IrO$_{3}$ & 94.1 & $-$5.41 & $-$10.03 & 12.60 & $-$1.22 & $-$0.60 & 0.87 & 0.35 [0.34, 0.36] \\
Ag$_{3}$LiRh$_{2}$O$_{6}$ & 98.5 & $-$0.57 & $-$3.85 & $-$2.98 & $-$4.61 & 1.07 & 0.66 & 0.32 [0.31, 0.32] \\
Na$_{2}$Mg(RhO$_{3}$)$_{2}$$^\dagger$ & 96.6 & 2.48 & $-$1.93 & 2.93 & 0.41 & $-$0.63 & 1.15 & 0.21 [0.18, 0.26] \\
$\beta$-Li$_{2}$IrO$_{3}$ & 93.8 & $-$6.14 & $-$7.19 & 13.66 & $-$0.88 & $-$0.48 & 0.75 & 0.21 [0.20, 0.22] \\
NaAg$_{3}$(RhO$_{3}$)$_{2}$$^\dagger$ & 101.3 & $-$9.41 & $-$4.20 & $-$10.04 & $-$11.78 & 0.45 & 0.81 & 0.05 [0.05, 0.05] \\
\end{tabular}
\end{ruledtabular}
\end{table*}

The hoppings between the $t_{2g}$ orbitals explain this trend. We take a bond whose two metal ions and two shared ligands
lie in the $xy$ plane of the cubic axes of the octahedra (Fig.~\ref{fig:workflow}a). The hopping $t_1$ couples $xz$ with
$xz$ and $yz$ with $yz$, the hopping $t_2$ couples $xz$ with $yz$ through the ligands, and the hopping $t_3$ couples the
two $xy$ orbitals, which point at each other across the shared edge. In second-order perturbation theory
$\Gamma = (8B/3)[3t_4^2 + 2t_2(t_1-t_3)]$, with $B>0$ and a small $t_4$~\cite{Winter2016}. Since $t_2$ is positive in all
compounds, the sign of $\Gamma$ is the sign of $t_1-t_3$. Our Wannier models confirm this rule in all \nHopR{} compounds
(Fig.~\ref{fig:trend}a,b).

The sign change comes from $t_3$, which contains two competing terms. The direct overlap of the two $xy$ orbitals
across the shared edge is negative, and it shrinks as the metal ions move apart. The hopping through the ligands vanishes
at 90\textdegree, where the ligand $p$ orbitals point at the nodes of the $xy$ orbitals, and it grows as the angle opens.
The second term wins above about \tThreeZero\textdegree. Accordingly, $\Gamma$ is positive in all compounds with a bridge
angle below \angNegMinR\textdegree{} and negative in all compounds above \angPosMaxR\textdegree.

In this way the bridge angle decides which off-diagonal coupling competes with $K$. At small angles a positive $\Gamma$ can
exceed $|K|$, as in $\beta$-Li$_2$IrO$_3$. At large angles a negative $\Gamma$ and $\Gamma'$ take over, as in
K$_3$Na(RhO$_3$)$_2$. The four compounds with the highest Kitaev fraction, Na$_3$Li(IrO$_3$)$_2$,
$\beta$-Na$_2$IrO$_3$, \NLR{} and \NaIr, have bridge angles between 98\textdegree{} and 101\textdegree{} and
$|\Gamma| < 0.2|K|$ (Fig.~\ref{fig:trend}c). However, a small $\Gamma$ alone does not make a large Kitaev fraction. In
Ag$_3$LiRh$_2$O$_6$ and Cu$_3$LiRh$_2$O$_6$, at similar angles, $K$ is small but $\Gamma'$ is as large as $K$.

The same dependence decides how strongly an error in the structure changes the couplings. The Kitaev fraction contains $\Gamma^2$, so it
changes little with the angle where $\Gamma$ is close to zero, and fast where $\Gamma$ is large. The relaxed structure of
\RuCl{} has a bridge angle \errRuRlx\textdegree{} larger than the refined single-crystal structure~\cite{Cao2016}, and its
Kitaev fraction rises from \fRuCao{} to \fRuRlx. In \NaIr, where $\Gamma$ is small, the relaxed and the measured
structures give Kitaev fractions within \dNaIrRlx{} of each other, although the relaxed bridge angle is
\errNaRlx\textdegree{} too large. We therefore compare all compounds with \RuCl{} in its measured structure, and we also
give its values in the relaxed structure, which is computed in the same way as all other compounds.

\subsection{The rhodate \NLR}

\begin{figure*}
\includegraphics[width=\textwidth]{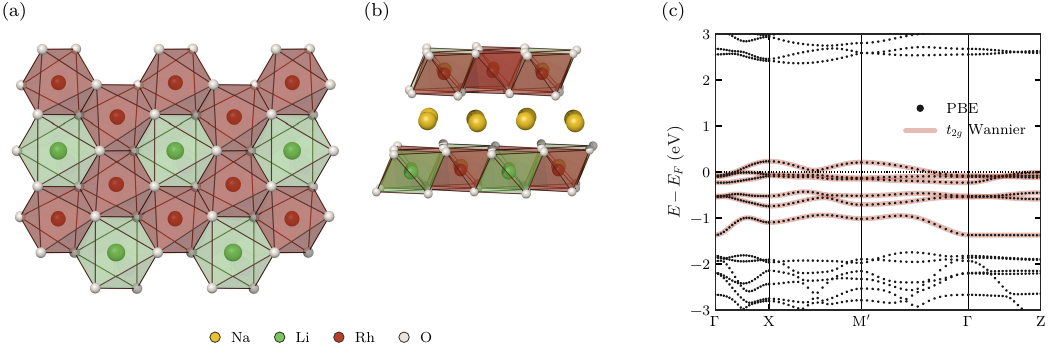}
\caption{\label{fig:rh}\NLR{} ($C2/m$) in its relaxed structure. (a) One LiRh$_2$O$_6$ honeycomb layer seen along its
normal, with RhO$_6$ (red) and LiO$_6$ (green) octahedra. (b) Side view of two layers with the Na between them. (c)
Bands of non-magnetic PBE without spin-orbit coupling (points) and of the $t_{2g}$ Wannier model (lines). X, M$'$ and Z are
$(\frac12,0,0)$, $(\frac12,\frac12,0)$ and $(0,0,\frac12)$ in the reciprocal basis of the primitive cell.}
\end{figure*}

Of the d$^5$ compounds without published magnetic measurement (marked in Table~\ref{tab:d5}), \NLR{} has the highest
Kitaev fraction, \fNLR. It lies on the PBE convex hull of Alexandria, and to the best of our knowledge it has not been
synthesized. Its structure is that of $\alpha$-Na$_2$RhO$_3$ with the Na of the honeycomb layer replaced by Li. The
honeycomb layers of edge-sharing RhO$_6$ octahedra have Li in the centres of the hexagons and are separated by layers of
Na (Fig.~\ref{fig:rh}a,b). The smaller Li closes the bridge angle from \angNaRh\textdegree{} in $\alpha$-Na$_2$RhO$_3$
to \angNLR\textdegree, and $\Gamma$ falls from \GamNaRh{} to \GamNLR\,meV. The same substitution takes \NaIr, at
\angNaIrR\textdegree, to Na$_3$Li(IrO$_3$)$_2$ at \angNaLiIr\textdegree{} (Table~\ref{tab:d5}). Lithium in the honeycomb
layer is thus a chemical route to the bridge angle at which $\Gamma$ vanishes.

The spin model assumes a Mott insulator with \jhalf{} moments. In non-magnetic PBE the six $t_{2g}$ bands of \NLR{} are
separated from the O $2p$ bands below and from the $e_g$ bands above, and the Wannier model reproduces them
(Fig.~\ref{fig:rh}c). With $U$ and spin-orbit coupling the compound is an insulator in zigzag order, with a gap of
\gapNLR\,eV, close to the gaps of Li$_2$RhO$_3$ and Na$_2$IrO$_3$ computed in the same way. The single-ion ground state of
the Wannier model is a Kramers doublet whose overlap with the ideal \jhalf{} doublet is \jwNLR. We also computed the phonons and found no dynamical
instability (see Sec.~\ref{sec:methods}).

Since the bridge angle depends on the Li in the honeycomb layer, the order of Li and Na decides whether the angle is
kept. In
(Na$_{1-x}$Li$_x$)$_2$IrO$_3$, Li replaces first the Na of the honeycomb layer, and the ordered Na$_3$LiIr$_2$O$_6$,
with alternating LiIr$_2$O$_6$ and Na$_3$ layers, forms as the majority phase of crystals with more Li~\cite{Manni2014}.
In \NLR{} exchanging a Li of the honeycomb layer with a Na of the neighbouring layer costs \EantiLo--\EantiHi\,eV per
pair. Against this energy stands the configurational entropy of the two kinds of sites. In equilibrium at 1000\,K about
\fracAnti\,\% of the hexagon centres hold a Na (Sec.~\ref{sec:methods}). To see what such a defect does, we computed the couplings of a $2\times2\times1$ cell with one antisite pair, in
which one hexagon centre in four holds a Na, about \antiFactor{} times the equilibrium fraction. The six bonds around the
Na open by \angLN\textdegree{}, and their $\Gamma'$ grows from \GpOrdC{} to \GpLN\,meV, while $\Gamma$ stays small
(\GamLN\,meV). The third-neighbour $J_3$ grows from \JthrOrdC{} to \JthrAntiC\,meV. The Kitaev fraction of the cell
falls from \fKordC{} to \fKantiC, against the ordered cell relaxed in the same way, without spin-orbit coupling (which
gives \fKordC{} instead of \fNLR{} in the structure of Table~\ref{tab:d5}). At the equilibrium fraction of antisites the
Kitaev fraction thus falls by a few hundredths, and the comparison with \RuCl{} does not change.

The Kitaev coupling of \NLR, $K$ = \KNLR\,meV, dominates. The largest of the other couplings is $\Gamma'$ = \GpNLR\,meV,
and $J$, $\Gamma$, $J_2$ and $J_3$ are below 1.5\,meV in magnitude (Table~\ref{tab:d5}). Its Kitaev fraction is larger
than that of \RuCl{} in both structures at every point of the scan of $U$ and $J_H$. Our spin-orbit Wannier fits give a
smaller spin-orbit coupling for Rh, 0.12\,eV instead of 0.15\,eV, and with it the Kitaev fraction changes by 0.01.

Two-site clusters miss the exchange processes that pass through the other neighbours of a bond. We included them with
six-site clusters, as Winter \emph{et~al.}\ did for Na$_2$IrO$_3$~\cite{Winter2016} (Sec.~\ref{sec:methods}). These
processes lower $|K|$ and raise $J_3$ in all compounds (Table~\ref{tab:six}). In \NLR{} $J_3$ grows from \JthrNLRtwo{}
to \JthrNLRsix\,meV, and the Kitaev fraction falls from \fNLR{} to \fNLRsix. In \RuCl{} it falls to \fRuCaoSix{} in the
measured structure and to \fRuRlxSix{} in the relaxed one. With six-site clusters \NLR{} thus stays far ahead of \RuCl{}
in its measured structure, and it is as close to the Kitaev model as \RuCl{} in its relaxed structure, whose bridge angle
is too large. The other rhodates without magnetic measurements fall further behind. In K$_2$Mg(RhO$_3$)$_2$, the next of
them in Table~\ref{tab:d5}, $J_3$ grows to \JthrKMgSix\,meV and the Kitaev fraction falls from \fKMgRlx{} to \fKMgSix{}
(Table~\ref{tab:sixall}).

\begin{table}
\caption{\label{tab:six}Kitaev coupling $K$, third-neighbour coupling $J_3$ (meV) and Kitaev fraction from two-site and six-site clusters, for central parameters.}
\begin{ruledtabular}
\footnotesize
\begin{tabular}{llrrrrrr}
 & & \multicolumn{2}{c}{$K$} & \multicolumn{2}{c}{$J_3$} & \multicolumn{2}{c}{$f_K$} \\ \cline{3-4}\cline{5-6}\cline{7-8}
compound & structure & two & six & two & six & two & six \\ \hline
Na$_3$Li(RhO$_3$)$_2$ & relaxed & $-$12.0 & $-$8.1 & 0.5 & 2.8 & 0.94 & 0.84 \\
K$_2$Mg(RhO$_3$)$_2$ & relaxed & $-$8.2 & $-$5.6 & 0.7 & 4.0 & 0.89 & 0.55 \\
$\alpha$-RuCl$_3$ & relaxed & $-$15.6 & $-$12.2 & 0.8 & 2.7 & 0.88 & 0.83 \\
$\alpha$-RuCl$_3$ & measured & $-$10.1 & $-$7.9 & 0.8 & 2.8 & 0.66 & 0.55 \\
Na$_2$IrO$_3$ & relaxed & $-$28.5 & $-$18.7 & 1.3 & 8.0 & 0.93 & 0.77 \\
Na$_3$Li(IrO$_3$)$_2$ & relaxed & $-$21.4 & $-$14.9 & 0.4 & 5.6 & 0.97 & 0.84 \\
RuBr$_3$ & relaxed & $-$12.9 & $-$10.0 & 1.0 & 3.5 & 0.92 & 0.83 \\
\end{tabular}
\end{ruledtabular}
\end{table}

\subsection{Quantum ground states}

The Kitaev fraction compares the size of the couplings, but it does not give the ground state. We therefore solved the
spin model of \NLR, \RuCl{} and \NaIr{} with their six-site couplings, averaged over the bonds, by exact diagonalization
on a periodic cluster of 24 sites (see Sec.~\ref{sec:methods} for details). To measure how close a ground state is to the spin liquid
we use the flux of the hexagons. For each hexagon $p$ the product of six spin components,
$W_p = 2^6 S_1^x S_2^y S_3^z S_4^x S_5^y S_6^z$, in which the spin component of each site is that of its bond that leaves
the hexagon, commutes with the Kitaev Hamiltonian~\cite{Kitaev2006}. Its expectation value $\langle W_p\rangle$ is 1 in the
Kitaev spin liquid and small in an ordered state.

\begin{figure*}
\includegraphics[width=\textwidth]{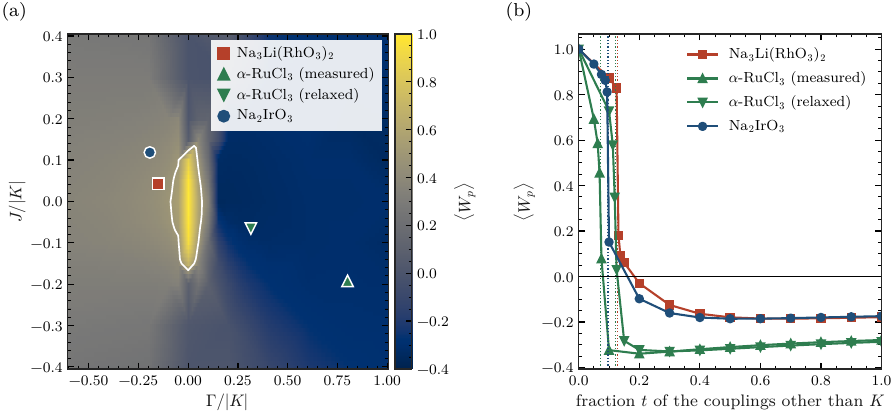}
\caption{\label{fig:ed}Ground states on the 24-site cluster. (a) Flux $\langle W_p\rangle$ of the $J$-$K$-$\Gamma$ model
with ferromagnetic $K$. The white line, $\langle W_p\rangle = 1/2$, encloses the spin-liquid region. The compounds are
placed by their six-site $J/|K|$ and $\Gamma/|K|$. (b) $\langle W_p\rangle$ along the path from the Kitaev model ($t = 0$)
to the full six-site model of each compound ($t = 1$), in which all couplings other than $K$ are multiplied by $t$.
Dotted lines mark the transition $t_c$.}
\end{figure*}

All three compounds have a zigzag ground state. Their static structure factor peaks at the M points of the Brillouin
zone, and $\langle W_p\rangle$ is small and negative (\WpNLR{} for \NLR). To compare how far they are from the spin
liquid, we start from the Kitaev model with the $K$ of each compound and add the other couplings, scaled by a factor $t$.
The flux stays close to 1 up to a critical value $t_c$ and then drops (Fig.~\ref{fig:ed}b). \NLR{} leaves the spin
liquid at $t_c = \tcNLR$. For \RuCl{} the transition lies at \tcRuCao{} in its measured structure and at \tcRuRlx{} in its relaxed
structure, and for \NaIr{} in its relaxed structure at \tcNaIr. The spin liquid of \NLR{} thus survives almost twice as
large a share of its other couplings as that of \RuCl{} in its measured structure. Figure~\ref{fig:ed}a places the compounds on the phase diagram of
the $J$-$K$-$\Gamma$ model, which leaves out $\Gamma'$, $J_2$ and $J_3$. \NLR{} lies at the edge of the spin-liquid
region, near $J = \Gamma = 0$, while \RuCl{} lies in the ordered region at positive $\Gamma$.

\subsection{Co$^{2+}$ compounds}

The high-spin d$^7$ ion Co$^{2+}$ also has a pseudospin-1/2 ground doublet, but its exchange involves both the $t_{2g}$
and the $e_g$ electrons~\cite{LiuKhaliullin2018,Sano2018}. In our calculations the direct exchange between the $d$ shells
gives small couplings and a low Kitaev fraction. The exchange through the ligands adds a ferromagnetic isotropic term
$\delta J_0$ on every edge-sharing bond, as the $e_g$--$e_g$ channel of Liu and Khaliullin
does~\cite{LiuKhaliullin2018}. In most edge-sharing oxides this term makes the total $J$ ferromagnetic and larger than
$|K|$, and $J_3$ is larger than $|K|$ as well (median $J_3/|K| = \JKox$). In \CoEdgeLe{} of the \CoEdgeDet{} edge-sharing
compounds with a well-defined value the Kitaev fraction is at most 0.08 (Table~\ref{tab:co} of the Supplementary
Information). In \nUndet{} others the antiferromagnetic direct exchange and the ferromagnetic exchange through the ligands
nearly cancel, and the Kitaev fraction depends on the details of the model. Our results agree with the quantum-chemical
calculations that find $K$ weaker than $J$ in Na$_3$Co$_2$SbO$_6$~\cite{Bhattacharyya2026}. For Na$_2$Co$_2$TeO$_6$ we
find $\fK = \fNaTeg$ and a small ferromagnetic $K$, unlike the dominant antiferromagnetic $K$ of the model fitted to its
thermodynamics~\cite{Li2026}.

\begin{figure}
\includegraphics[width=\columnwidth]{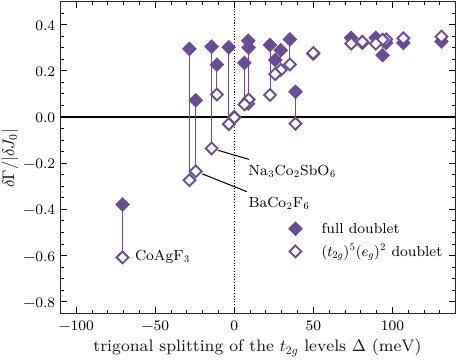}
\caption{\label{fig:cogamma}Anisotropic part of the exchange through the ligands in the edge-sharing Co$^{2+}$
compounds, $\delta\Gamma/|\delta J_0|$ (bond means), against the trigonal splitting $\Delta$ of the $t_{2g}$ levels.
Filled symbols are the projection on the full single-ion doublet, open symbols the projection on the
$(t_{2g})^5(e_g)^2$ doublet, and a line joins the two values of a compound. KCoGe$_2$O$_5$F, with $\Delta \approx
-280$\,meV and $\delta\Gamma/|\delta J_0| \approx -0.9$ in both projections, lies outside the axes.}
\end{figure}

The anisotropic part of the exchange through the ligands depends on the shape of the single-ion doublet. Projected on the
doublet, the isotropic $\delta J_0\,\mathbf{S}_i\cdot\mathbf{S}_j$ gives an off-diagonal term $\delta\Gamma =
\delta\Gamma'$, whose sign depends on whether the doublet is easy-plane or easy-axis. In the $(t_{2g})^5(e_g)^2$ doublet
used in Refs.~\cite{LiuKhaliullin2018,Sano2018,Liu2020}, this anisotropy follows the trigonal splitting $\Delta$ of the
$t_{2g}$ levels, and $\delta\Gamma$ has the sign of $\Delta$ (Fig.~\ref{fig:cogamma}). Liu \emph{et~al.}\ found in the
same way that a trigonal field produces a $\Gamma'$ with the sign of $\Delta$~\cite{Liu2020}. However, in our Wannier
models the trigonal field also mixes $t_{2g}$ and $e_g$ states, with on-site elements of tens of meV. This mixing makes
the full doublet easy-plane in nearly all compounds, whatever the sign of $\Delta$, and $\delta\Gamma$ positive. Only a
large negative $\Delta$, as in CoAgF$_3$ and KCoGe$_2$O$_5$F, keeps $\delta\Gamma$ negative.

The pseudospin model of Co$^{2+}$ assumes that the exchange is small compared with the gap to the first excited
single-ion doublet. In \nLowEone{} of the \nCo{} cobaltates this gap is below 20\,meV, only a few times the exchange, so
the excited doublet mixes into the low-energy states. This mixing affects mostly the anisotropic terms, $K$ and
$\delta\Gamma$. The ferromagnetic $\delta J_0$, which makes $J$ larger than $|K|$, depends little on the shape of the
doublet.

\subsection{Comparison with experiment}

\begin{table*}
\caption{\label{tab:val}Classical ground state of the models (central parameters, neighbours up to the third) against the measured order, with the two-site couplings (two) and with the corrections of the hexagon cluster (six). The d$^5$ compounds in their relaxed cells and in measured cells, the Co$^{2+}$ compounds in their PBE cells with the exchange through the ligands. Counted only if measured by neutron diffraction (with resonant x-ray diffraction for the two Li$_2$IrO$_3$) or $\mu$SR. The verdict uses the six-site model where there is one.}
\begin{ruledtabular}
\begin{tabular}{lllllc}
compound & cell & measured & model, two & model, six & verdict \\ \hline
$\alpha$-RuCl$_{3}$ & relaxed & zigzag~\cite{Johnson2015} & zigzag & zigzag & agree \\
$\alpha$-RuCl$_{3}$ & measured & zigzag~\cite{Johnson2015} & zigzag & zigzag & agree \\
$\alpha$-Na$_{2}$IrO$_{3}$ & relaxed & zigzag~\cite{Ye2012} & spiral & zigzag & agree \\
$\alpha$-Na$_{2}$IrO$_{3}$ & measured & zigzag~\cite{Ye2012} & zigzag & zigzag & agree \\
$\alpha$-Li$_{2}$IrO$_{3}$ & relaxed & incomm. non-coll.~\cite{Williams2016} & FM & collinear, irregular & disagree \\
$\alpha$-Li$_{2}$IrO$_{3}$ & measured & incomm. non-coll.~\cite{Williams2016} & zigzag & zigzag & disagree \\
$\beta$-Li$_{2}$IrO$_{3}$ & relaxed & incomm. non-coll.~\cite{Biffin2014} & collinear, irregular & -- & disagree \\
Ag$_{3}$LiIr$_{2}$O$_{6}$ & relaxed & incomm. non-coll.~\cite{Bahrami2021} & spiral & zigzag & disagree \\
RuBr$_{3}$ & relaxed & zigzag~\cite{Imai2022} & zigzag & zigzag & agree \\
Ag$_{3}$LiRh$_{2}$O$_{6}$ & relaxed & incomm. non-coll.~\cite{Bahrami2022} & zigzag & FM & disagree \\
Na$_{3}$Co$_{2}$SbO$_{6}$ & PBE & zigzag~\cite{Yan2019} & zigzag & -- & agree \\
Na$_{2}$Co$_{2}$TeO$_{6}$ & PBE & zigzag~\cite{Bera2017} & zigzag & -- & agree \\
Li$_{3}$Co$_{2}$SbO$_{6}$ & PBE & FM layers~\cite{Vivanco2020} & zigzag & -- & disagree \\
BaCo$_{2}$(AsO$_{4}$)$_{2}$ & PBE & incomm. coll.~\cite{Regnault2018} & zigzag & -- & disagree \\
CoTiO$_{3}$ & PBE & FM layers~\cite{Yuan2020} & FM & -- & agree \\
$\alpha$-Li$_{2}$RhO$_{3}$ & relaxed & spin glass~\cite{Luo2013} & zigzag & zigzag & -- \\
Ag$_{3}$Co$_{2}$SbO$_{6}$ & PBE & zigzag (GGA+U)~\cite{Zvereva2016} & multi-q, $q$ = (1/2, 0), (1/2, 1/2) & -- & -- \\
BaCo$_{2}$(PO$_{4}$)$_{2}$ & PBE & short-range~\cite{Nair2018} & zigzag & -- & -- \\
RuI$_{3}$ & relaxed & no order (metal)~\cite{Ni2021} & spiral & zigzag & -- \\
CoGeO$_{3}$ & PBE & AFM (orthopyroxene)~\cite{CoGeO3exp} & zigzag & -- & -- \\
$\beta$-Na$_{2}$IrO$_{3}$ & relaxed & AFM-like transition 13.6 K~\cite{ISIS2025} & collinear, irregular & -- & -- \\
\end{tabular}
\end{ruledtabular}
\end{table*}

Table~\ref{tab:val} compares the classical ground state of the models with the magnetic order measured by neutron
diffraction or $\mu$SR. Of the \nCountedR{} comparisons, \valCounts. The models give the zigzag order of \RuCl{} in both
structures, of \NaIr{} in its measured structure, of RuBr$_3$, of Na$_3$Co$_2$SbO$_6$ and of Na$_2$Co$_2$TeO$_6$, and the
ferromagnetic layers of CoTiO$_3$.

In \NaIr{} the relaxed structure has a bridge angle \errNaRlx\textdegree{} larger than measured, and the two-site model
orders in a spiral. The six-site clusters raise $J_3$, which turns the spiral into the measured zigzag order. The other
mismatches have identifiable causes. The two Li$_2$IrO$_3$ polymorphs have small bridge angles and a positive $\Gamma$
larger than $|K|$, and their models miss the measured incommensurate
orders~\cite{Williams2016,Biffin2014}. Winter \emph{et~al.}\ found the same zigzag state as we do for their model of
$\alpha$-Li$_2$IrO$_3$ in its measured structure, and obtained the measured counter-rotating spiral only with a smaller
$J_3$ and anisotropic second-neighbour couplings~\cite{Winter2016}. Ag$_3$LiIr$_2$O$_6$ has a large antiferromagnetic $J$
and a large $\Gamma'$ (Table~\ref{tab:d5}). Its two-site model
orders in a spiral, close to the measured incommensurate order~\cite{Bahrami2021}, and the larger $J_3$ of the six-site
clusters makes it zigzag. For Ag$_3$LiRh$_2$O$_6$ we find, as Ref.~\cite{Insuasti2026}, a $\Gamma'$ as large as $K$,
but not the measured incommensurate order. Its trigonal crystal field is larger than the spin-orbit coupling, so the
single-ion doublet departs from \jhalf{} (overlap \jwAgRh, against \jwNLR{} for \NLR), as Bahrami \emph{et~al.}\
concluded from x-ray spectroscopy~\cite{Bahrami2022}. Its $t_{2g}$ bands are also entangled with the Ag $4d$ bands, and
its Wannier model is the least accurate of the set.

The two cobaltates that the models miss lie near a boundary of the classical phase diagram. With a ferromagnetic $J$
and an antiferromagnetic $J_3$, ferromagnetic and zigzag order have the same classical energy at $J_3 = |J|/3$.
Li$_3$Co$_2$SbO$_6$ and BaCo$_2$(AsO$_4$)$_2$ both have $J_3/|J| \approx \JJcoMis$, just on the zigzag side. Their measured
orders, ferromagnetic layers and an incommensurate double zigzag~\cite{Vivanco2020,Regnault2018}, belong to the region
around this boundary~\cite{Maksimov2022}. Na$_3$Co$_2$SbO$_6$ and Na$_2$Co$_2$TeO$_6$, with a larger $J_3/|J|$, are zigzag
in model and experiment, and CoTiO$_3$, with a small $J_3$, is ferromagnetic in both.

The Curie-Weiss temperatures point to the same third-neighbour exchange. With two-site couplings, every d$^5$ compound
with a negative measured $\theta_\mathrm{CW}$ comes out positive, because the ferromagnetic $K$ dominates the sum over
the bonds. The antiferromagnetic $J_3$ of the six-site clusters lowers $\theta_\mathrm{CW}$. For \NaIr{} in its relaxed
structure it goes from +\thNaIrTwo\,K to \thNaIrSix\,K, towards the measured \thNaIrMeas\,K~\cite{Choi2012}. Bonds
between the layers, which our models leave out, change $\theta_\mathrm{CW}$ by up to \dThIL\,K. We do not compare the
Curie-Weiss temperatures of the Co$^{2+}$ compounds, because the measured fits start at \cwStart\,K or above, where the
excited single-ion doublets are populated.

\section{Discussion}

Jackeli and Khaliullin derived the Kitaev coupling for a bridge angle of 90\textdegree, where the hopping through the
ligands gives no $\Gamma$~\cite{Jackeli2009}. In real compounds the direct hopping between the metal ions adds to the
hopping through the ligands, and the angle is larger. Our calculations show that in the d$^5$ honeycombs the two
contributions to the $xy$ hopping cancel near \tThreeZero\textdegree, and that $\Gamma$ changes sign close to this
angle. Below it $\Gamma$ is positive and grows fast as the angle closes. In our view, a bridge angle near 98\textdegree,
rather than 90\textdegree, is the target for a d$^5$ Kitaev material, although a small $\Gamma$ alone is not enough.
The compound \RuCl, with a measured angle of 94\textdegree, lies on the side where $\Gamma$ is large and positive, as in the
published models of this compound~\cite{Winter2016,Maksimov2020}.

The compounds closest to the Kitaev model are not new structure types. Na$_3$Li(IrO$_3$)$_2$ and \NLR{} are
Na$_2$IrO$_3$ and Na$_2$RhO$_3$ with Li in the honeycomb layer, and the substitution helps because it closes the bridge
angle to about 98\textdegree, where $\Gamma$ is small. The iridate forms as the ordered majority phase of
(Na,Li)$_2$IrO$_3$ crystals and orders at 5.5\,K~\cite{Manni2014}, against 15.3\,K for Na$_2$IrO$_3$~\cite{Choi2012}.
This agrees with its larger Kitaev fraction, although a lower ordering temperature can have other causes. For the rhodate
we predict the same cation order. Its couplings are closer to the Kitaev model than those of \RuCl{} in its measured
structure, with two-site and six-site clusters and on 24 sites. In the relaxed structures the two compounds are close,
but the relaxed \RuCl{} owes its high Kitaev fraction to a bridge angle that is too large. Like \RuCl, \NLR{} should
order in a zigzag pattern. Its other couplings would have to shrink by a factor of about \facNLR{} for its ground state
to reach the spin liquid, against a factor of about \facRuCao{} for \RuCl{} in its measured structure. The largest of
them are $\Gamma'$ and $J_3$. Calculations under strain or pressure could show whether these two can be reduced.

The cobaltates were proposed as Kitaev materials because the exchange paths through the $e_g$ orbitals should cancel the
couplings other than $K$~\cite{LiuKhaliullin2018,Sano2018}. In our calculations the exchange through the ligands instead
adds a ferromagnetic Heisenberg term that is larger than $|K|$ in most edge-sharing oxides, and $J_3$ is larger than $|K|$
as well. None of the cobaltates with a well-defined Kitaev fraction comes close to the Kitaev model.

Our couplings rest on several approximations. The largest uncertainty comes from the structure. With our settings the
bridge angle is off by up to 2\textdegree. This error changes the Kitaev fraction by up to 0.2 where $\Gamma$ is large,
as in \RuCl, and much less where $\Gamma$ is small, as in \NLR. Six-site clusters lower the Kitaev fraction by about 0.1,
mostly through $J_3$, and still longer-range processes may lower it further. The Coulomb interaction is local and taken
from earlier work. Non-local terms can raise all couplings several times~\cite{Eichstaedt2019}, which changes their
scale more than their ratios. The crystal field and the hoppings come from non-magnetic PBE. The 24-site cluster is
small, and its couplings are averaged over the bonds. The Co$^{2+}$ compounds are in their PBE structures.

In summary, we computed the exchange couplings of \nSet{} honeycomb and hyperhoneycomb compounds with one method, from
Wannier models to exact diagonalization of clusters. In the d$^5$ compounds the sign of $\Gamma$ follows the hopping
between the $xy$ orbitals across the shared edge, and $\Gamma$ vanishes near a bridge angle of 97--98\textdegree. Lithium
in the honeycomb layer brings Na$_2$IrO$_3$ and Na$_2$RhO$_3$ to this angle. The resulting rhodate \NLR{} is an insulator
on the convex hull with \jhalf{} moments and a stable cation order, and its Kitaev fraction with six-site clusters is \fNLRsix, against \fRuCaoSix{} for \RuCl{} in its measured structure.
We suggest it as a target for synthesis and magnetic measurements. In the edge-sharing cobaltates the ferromagnetic
exchange through the ligands and $J_3$ dominate, and none of them comes close to the Kitaev model.

\section{Methods}
\label{sec:methods}

\textit{Compounds.} We searched the PBE tables of Alexandria~\cite{Schmidt2024,Cavignac2026} for compounds with at most
80 atoms in the cell, within 30\,meV/atom of the convex hull, in which Ir, Rh, Ru or Co ions sit in octahedra of O, S, Se,
Te, F, Cl, Br or I that share edges or corners and form a three-connected net. This gives \nNet{} compositions. In
\nNetOxi{} of them the formula allows Ir$^{4+}$, Rh$^{4+}$, Ru$^{3+}$ or Co$^{2+}$. We removed the compounds with more
than five elements, with hydrogen, or with a second ion that could share the site of the magnetic ion (another 4d or 5d
metal next to Ir, Rh and Ru, and Mg, Zn, Cd or a 3d metal next to Co), which leaves \nNetClean. The PBE moment on the
metal ion then fixes its electron count. We kept the \nNetMom{} compositions with 0.35--1.15\,$\mu_B$ (low-spin d$^5$)
or 2.3--3.05\,$\mu_B$ (high-spin d$^7$), each in its lowest structure. Of the \nNetNoMom{} others, \nNetNoMomZero{}
have almost no moment on the metal ion. Most of their formulas admit both Rh$^{4+}$ and Rh$^{3+}$, or Ir$^{4+}$ and
Ir$^{3+}$, as K$_2$Sn(RhO$_3$)$_2$ with Sn$^{4+}$, and PBE gives the non-magnetic d$^6$ ion.
We then removed 26 compositions, those with a second open-shell ion, with an actinide or Pr, with a net that is neither a
honeycomb nor a hyperhoneycomb, or with an implausible charge assignment. To the remaining 50 we added the hyperhoneycomb
polymorphs $\beta$-Li$_2$RhO$_3$ and $\beta$-Na$_2$RhO$_3$, which lie within 2\,meV/atom of the hull, and three reference
compounds with a measured magnetic order, the honeycomb polymorph \NaIr, \RuCl{} (31\,meV/atom above the hull) and
Ag$_3$LiIr$_2$O$_6$ (37\,meV/atom). The other polymorphs within 30\,meV/atom have the compositions RuBr$_3$, RuI$_3$,
CoAgF$_3$, CoTeO$_3$ and Co$_2$P$_2$O$_7$, which are already in the set. The \nSet{} compounds are \nDfive{} d$^5$
compounds (\nIr{} Ir$^{4+}$, \nRh{} Rh$^{4+}$, \nRu{} Ru$^{3+}$) and \nCo{} Co$^{2+}$ compounds, \nCoEdge{} with
edge-sharing octahedra and \nCoCorner{} corner-sharing (111) bilayer fluorides. PBE gives Ir$^{5+}$ in Ir$_2$PbO$_6$, and
we leave it out of the tables. The tables mark a compound when neither a magnetic measurement nor exchange couplings have
been published for it, in this structure or in a polymorph with the same magnetic layer.

\textit{Structures.} The d$^5$ compounds were relaxed with VASP~6.6.1~\cite{Kresse1996}, the projector augmented-wave
method~\cite{Blochl1994} with the data sets of MatPES~\cite{Kaplan2025}, the PBEsol functional~\cite{Perdew2008}, a
Hubbard $U$ on the metal $d$ shell in the rotationally invariant form of Dudarev~\cite{Dudarev1998}, and spin-orbit
coupling, at 680\,eV with a $\Gamma$-centred $k$ spacing of 0.25\,\AA$^{-1}$, until the forces were below
0.01\,eV/\AA. The value of $U$ is $U-J_H$ of the exchange model below (1.4\,eV for Ir, 2.3\,eV for Rh, 2.4\,eV for Ru).
The relaxations start from the PBE structures with ferromagnetic moments. With spin-orbit coupling, ferromagnetic and
zigzag order give the same bridge angle within \dAngFmZz\textdegree. The PBE structure of $\alpha$-Li$_2$IrO$_3$ is
dimerized, so we relaxed it from its measured structure. For $\alpha$-Li$_2$RhO$_3$ we use its zigzag structure of the
benchmark. For the benchmark we also relaxed the four measured structures with PBEsol+$U$ without spin-orbit coupling,
with and without the D3 correction~\cite{Grimme2010}, and with r$^2$SCAN+rVV10~\cite{Furness2020,Ning2022}
(Table~\ref{tab:bench}). The Co$^{2+}$ compounds are taken in their PBE structures.

\textit{Hoppings.} The hoppings come from non-magnetic PBE~\cite{Perdew1996} with the same data sets, without $U$ or
spin-orbit coupling, at 520\,eV with $\Gamma$-centred meshes, a self-consistent run and a non-self-consistent run on the
full mesh that writes the Wannier90 overlaps~\cite{Pizzi2020}. From these we built projective Wannier functions,
disentangled where the target bands are entangled with others. The models have the three $t_{2g}$ orbitals per ion for
d$^5$, the five $d$ orbitals per ion for Co$^{2+}$, and for Co$^{2+}$ also a $d$+ligand-$p$ model for the exchange
through the ligands. Spin-orbit calculations of eight d$^5$ compounds give an on-site coupling of
\lamIrLo--\lamIrHi\,eV for Ir and \lamRhLo--\lamRhHi\,eV for Ru and Rh.

\textit{Exchange couplings.} The two-site cluster has the Wannier on-site matrices and the hoppings of one bond, atomic
spin-orbit coupling and the Coulomb interaction. For d$^5$ we use the Kanamori form on the $t_{2g}$ shell with $U$,
$J_H$, $\lambda$ = 1.7, 0.3, 0.4\,eV for Ir$^{4+}$ and 3.0, 0.6, 0.15\,eV for Ru$^{3+}$~\cite{Winter2016}, and 2.58, 0.29,
0.15\,eV for Rh$^{4+}$~\cite{Shen2025}, and repeat the calculation with $\lambda = 0.12$\,eV for Ru and Rh. For Co$^{2+}$
we use the spherical Slater interaction on the full $d$ shell with $U_{t_{2g}} = 3.25$\,eV, $J_{t_{2g}} = 0.7$\,eV,
$F_4/F_2 = 5/8$ and $\lambda = 0.06$\,eV~\cite{Winter2022}. The values of $U$ and $J_H$ are scanned by $\pm 20$\,\%, one
at a time. The
four lowest two-site states are projected onto products of the single-ion pseudospin doublets and orthonormalized, and
the phases of the doublets are fixed by maximal overlap with the ideal cubic doublet~\cite{Winter2016}. A point of the
scan is discarded if the projection of one of the four states has a norm below 0.5. With $H_{ij} =
\mathbf{S}_i^T \mathsf{J}_{ij} \mathbf{S}_j$, $S=1/2$ and positive values antiferromagnetic, the tensor of a bond whose
two metal ions and two shared ligands lie in the plane normal to the cubic $z$ axis gives $J = (J_{xx}+J_{yy})/2$, $K =
J_{zz}-J$, $\Gamma = (J_{xy}+J_{yx})/2$ and $\Gamma' = (J_{xz}+J_{zx}+J_{yz}+J_{zy})/4$. The couplings $J_2$ and $J_3$ are the isotropic
parts of the second- and third-neighbour tensors. Our implementation reproduces the two-site couplings of Na$_2$IrO$_3$
computed from the published hoppings of Ref.~\cite{Winter2016} within \gateMax\,meV, and the couplings of
BaCo$_2$(AsO$_4$)$_2$ computed from the hoppings of Ref.~\cite{Maksimov2022} within \gateCo\,K.

\textit{Exchange through the ligands.} For the edge-sharing Co$^{2+}$ bonds we add the Goodenough-Kanamori exchange
$\delta J_0\,\mathbf{S}_i\cdot\mathbf{S}_j$ of Eqs.~(28) and (30) of Ref.~\cite{Winter2022}, with $t_{pd}$ and
$\Delta_{pd}$ fitted for each bond to the four Co--ligand pairs of its two bridging ligands. We project it on the same
full single-ion doublets as the direct exchange. With $P\mathbf{S}_iP = G_i\boldsymbol{\sigma}_i$, the correction is
$\delta\mathsf{J}_{ij} = (9/25)\,\delta J_0\,G_i^TG_j$, the first-order projection for any site symmetry, which equals
Eqs.~(38)--(43) of Ref.~\cite{Winter2022} on a trigonal site. Two other projections enter the uncertainty, the part of
$G$ axial about [111] on the same doublet, and the $(t_{2g})^5(e_g)^2$ doublet of Ref.~\cite{Winter2022}. A compound is
undetermined when its Kitaev fraction spans more than 0.3.

\textit{Larger clusters.} The six-site clusters are the hexagon, which gives $J_2$ and $J_3$, and the bridge cluster of
Ref.~\cite{Winter2016}, one bond with the two other neighbours of each end site, which gives the nearest-neighbour
couplings. We solve them with the same Hamiltonian as the two-site clusters and project the low-energy states on the
pseudospin products. On the published hoppings of Ref.~\cite{Winter2016} the bridge cluster reproduces the published
six-site couplings within \bridgeGate\,meV. These clusters are built for the honeycomb lattice, so the hyperhoneycombs
keep their two-site couplings. The spin model on 24 sites is solved by Lanczos diagonalization on the periodic
hexagonal cluster with the full symmetry of the lattice, which contains the M and K points~\cite{Chaloupka2013}. The
transition $t_c$ is the peak of the fidelity susceptibility of the ground state along the path. The code reproduces the
exact energy and the flux $\langle W_p\rangle = 1$ of the Kitaev model on this cluster, and the exactly solvable points of
the Kitaev-Heisenberg model~\cite{Chaloupka2013}.

\textit{Ground states.} The classical ground state of each model, with all tensors up to third neighbours, comes from a
Luttinger-Tisza minimization, checked by simulated annealing on periodic supercells where the constraint on the spin
length fails. It is labelled FM, N\'eel, zigzag or stripy when the collinearity (the largest eigenvalue of
$N^{-1}\sum_i\mathbf{S}_i \mathbf{S}_i^T$ with $|\mathbf{S}_i| = 1$) exceeds 0.99, canted between 0.90 and 0.99, and by
its ordering vector otherwise. The Curie-Weiss temperature follows from $\theta_n = -[S(S+1)/3k_B]\sum_j
\mathbf{n}^T\mathsf{J}_{0j}\mathbf{n}$, averaged over $x$, $y$ and $z$.

\textit{Cation order and phonons of \NLR.}
For the cation order we exchanged one Li of the honeycomb layer with one Na of
the neighbouring Na layer in a $2\times2\times1$ supercell (48 atoms), relaxed the atoms at fixed cell with PBEsol+$U$,
and compared the energy with that of the ordered supercell, for the nearest and for the farthest Na. With one Li site and
three Na sites per formula unit, the equilibrium fraction $n$ of hexagon centres that hold a Na follows from
$n^2/[(1-n)(3-n)] = \exp(-\Delta E/k_BT)$, with $\Delta E$ the energy of the farther pair. The couplings of the cell with
the nearest pair come from a Wannier model of the whole 48-atom cell with the same settings as all other compounds, and
we compare them with those of the ordered cell relaxed in the same way. \\
The phonons were computed with phonopy~\cite{Togo2023} from displacements of 0.01\,\AA{}, at the zone centre in the
primitive cell with PBEsol+$U$ and spin-orbit coupling, and over the whole zone in a $2\times2\times1$ supercell
(48 atoms) with ferromagnetic PBEsol+$U$ without spin-orbit coupling, each in the structure relaxed with the same
settings. With spin-orbit coupling all phonons at the zone centre are real, and the lowest optical mode lies at
\phLow\,THz. Without spin-orbit coupling one optical branch is soft near the zone centre. The energy along this mode
rises with spin-orbit coupling (\fzSoc\,meV per cell at a displacement of 0.1\,\AA), so the soft branch is not an
instability. \\

\begin{acknowledgments}
P.R.P. and M.A.L.M. were supported by a collaboration between the Kavli Foundation, Klaus Tschira Stiftung, and Kevin
Wells, as part of the SuperC collaboration, and by the Simons Foundation through the Collaboration on New Frontiers in
Superconductivity (Grant No.\ SFI-MPS-NFS-00006741-10).

The authors also acknowledge the Claude credits and subscriptions given through the Claude Science cohort of Anthropic.
\end{acknowledgments}

\section*{AI Use Disclosure}
We used Claude Code (Anthropic) to help with the calculations, methodology, and drafting of the manuscript. We take responsibility for the results and conclusions.

\bibliography{references}

\clearpage
\onecolumngrid
\appendix
\section*{Supplementary Information}

\renewcommand{\thetable}{S\arabic{table}}
\renewcommand{\thefigure}{S\arabic{figure}}
\setcounter{table}{0}
\setcounter{figure}{0}

\subsection*{S1. Couplings in the PBE structures and in measured structures}

Table~\ref{tab:d5pbe} gives the couplings of the d$^5$ compounds in their PBE structures and in the measured structures
of \NaIr~\cite{Choi2012}, \RuCl~\cite{Johnson2015} and $\alpha$-Li$_2$IrO$_3$~\cite{Gretarsson2013}. For these structures
two Wannier models with different energy windows were built, and the uncertainty range covers both. The structure of
\RuCl{} of Ref.~\cite{Johnson2015}, which Ref.~\cite{Winter2016} used, has atomic positions from a calculation and gives
$\fK = \fRuJohn$, against \fRuCao{} in the refined single-crystal structure of Ref.~\cite{Cao2016} that we use in the main
text. Table~\ref{tab:sixpbe} gives the six-site clusters of the same measured structures and of the published hoppings
of Ref.~\cite{Winter2016}.

\begin{table}[H]
\caption{\label{tab:d5pbe}Couplings of the d$^5$ compounds in their PBE structures and in measured structures, in meV (means over the nearest-neighbour bonds of the cell; $J_2$ and $J_3$ isotropic) for the central interaction parameters, and the Kitaev fraction $f_K$ with its uncertainty range in brackets (see Methods). $\theta$: mean M--X--M bridge angle. $\dagger$: no published magnetic measurement or exchange couplings. exp: measured structure. The range of Cu$_3$LiRh$_2$O$_6$ includes $\pm0.085$ for its poor Wannier fit. Ir$_2$PbO$_6$ is left out (PBE gives Ir$^{5+}$).}
\begin{ruledtabular}
\begin{tabular}{llcrrrrrrc}
compound & & $\theta$ (deg) & $J$ & $K$ & $\Gamma$ & $\Gamma'$ & $J_2$ & $J_3$ & $f_K$ \\ \hline
Na$_{3}$Li(IrO$_{3}$)$_{2}$ &  & 98.3 & 0.12 & $-$20.42 & 2.30 & $-$1.67 & $-$0.74 & 0.35 & 0.98 [0.98, 0.98] \\
$\alpha$-Na$_{2}$IrO$_{3}$ (exp) & exp & 98.5 & 0.70 & $-$24.01 & 1.07 & $-$3.24 & $-$0.81 & 1.12 & 0.97 [0.97, 0.97] \\
Na$_{3}$Li(RhO$_{3}$)$_{2}$ & $\dagger$ & 98.3 & 0.33 & $-$10.41 & $-$1.24 & $-$1.89 & $-$0.63 & 0.35 & 0.95 [0.94, 0.96] \\
RuBr$_{3}$ &  & 96.2 & $-$0.72 & $-$14.51 & $-$0.94 & $-$3.94 & $-$0.44 & 0.66 & 0.92 [0.92, 0.93] \\
$\beta$-Li$_{2}$RhO$_{3}$ & $\dagger$ & 94.0 & $-$0.53 & $-$8.00 & 1.71 & $-$1.19 & $-$0.42 & 0.37 & 0.92 [0.91, 0.92] \\
$\alpha$-RuCl$_{3}$ &  & 95.2 & $-$1.23 & $-$14.57 & 3.26 & $-$3.38 & $-$0.34 & 0.69 & 0.90 [0.89, 0.91] \\
$\beta$-Na$_{2}$IrO$_{3}$ &  & 101.7 & 0.60 & $-$25.96 & $-$7.02 & $-$4.10 & $-$0.86 & 0.44 & 0.90 [0.89, 0.90] \\
$\alpha$-Li$_{2}$RhO$_{3}$ &  & 94.1 & $-$0.50 & $-$8.11 & 2.13 & $-$1.43 & $-$0.50 & 0.65 & 0.89 [0.88, 0.91] \\
$\alpha$-Na$_{2}$IrO$_{3}$ &  & 101.3 & 2.14 & $-$25.95 & $-$6.54 & $-$5.70 & $-$1.14 & 1.09 & 0.89 [0.88, 0.90] \\
K$_{2}$Mg(RhO$_{3}$)$_{2}$ & $\dagger$ & 98.8 & 1.70 & $-$6.13 & $-$0.53 & 1.05 & $-$0.48 & 0.53 & 0.87 [0.81, 0.91] \\
K$_{2}$Ca(RhO$_{3}$)$_{2}$ & $\dagger$ & 101.8 & $-$0.83 & $-$17.43 & $-$6.37 & $-$2.94 & $-$0.57 & 1.60 & 0.85 [0.83, 0.87] \\
Ag$_{3}$LiIr$_{2}$O$_{6}$ &  & 99.5 & $-$0.22 & $-$14.55 & $-$2.06 & $-$6.76 & 0.68 & 0.22 & 0.81 [0.80, 0.81] \\
$\alpha$-Na$_{2}$RhO$_{3}$ & $\dagger$ & 100.5 & $-$1.50 & $-$11.59 & $-$5.18 & $-$5.01 & $-$0.95 & 0.80 & 0.71 [0.69, 0.72] \\
$\beta$-Na$_{2}$RhO$_{3}$ & $\dagger$ & 101.3 & $-$2.09 & $-$10.08 & $-$5.00 & $-$3.33 & $-$0.70 & 0.28 & 0.68 [0.66, 0.70] \\
RuI$_{3}$ &  & 97.1 & $-$2.16 & $-$10.08 & $-$5.17 & $-$4.73 & $-$0.93 & 0.66 & 0.65 [0.64, 0.66] \\
$\alpha$-Li$_{2}$IrO$_{3}$ (exp) & exp & 94.4 & $-$3.50 & $-$14.24 & 8.70 & $-$3.79 & $-$0.57 & 1.20 & 0.64 [0.64, 0.65] \\
$\alpha$-RuCl$_{3}$ (exp) & exp & 93.5 & $-$2.61 & $-$8.36 & 7.01 & $-$1.91 & $-$0.41 & 0.84 & 0.53 [0.52, 0.54] \\
K$_{3}$Na(RhO$_{3}$)$_{2}$ & $\dagger$ & 103.4 & $-$4.45 & $-$8.27 & $-$8.22 & $-$5.73 & $-$1.17 & 0.34 & 0.36 [0.36, 0.36] \\
Ag$_{3}$LiRh$_{2}$O$_{6}$ &  & 99.2 & $-$2.70 & $-$4.46 & $-$4.05 & $-$5.58 & 0.71 & 0.63 & 0.26 [0.26, 0.27] \\
Cu$_{3}$LiRh$_{2}$O$_{6}$ & $\dagger$ & 98.1 & $-$2.23 & $-$2.91 & $-$2.61 & $-$3.78 & 0.51 & 0.74 & 0.26 [0.17, 0.34] \\
Na$_{2}$Mg(RhO$_{3}$)$_{2}$ & $\dagger$ & 96.5 & 2.40 & $-$2.19 & 2.20 & 0.50 & $-$0.49 & 0.84 & 0.24 [0.20, 0.27] \\
$\beta$-Li$_{2}$IrO$_{3}$ &  & 93.6 & $-$5.68 & $-$5.15 & 13.03 & $-$0.55 & $-$0.47 & 0.56 & 0.16 [0.15, 0.17] \\
NaAg$_{3}$(RhO$_{3}$)$_{2}$ & $\dagger$ & 101.9 & $-$9.89 & $-$4.55 & $-$10.38 & $-$11.92 & 0.04 & 0.72 & 0.06 [0.05, 0.06] \\
\end{tabular}
\end{ruledtabular}
\end{table}

\begin{table}[H]
\caption{\label{tab:sixpbe}Nearest-neighbour $K$ (meV, NN1 mean) and $f_K$ of the two-site cluster, the hexagon and the six-site bridge cluster (one bond and the two other neighbours of each end site; $J_2$, $J_3$ from the hexagon). (W): from the hoppings published in Ref.~\cite{Winter2016}; the other rows from our Wannier models of the $\alpha$ phases, in the PBE cell or the experimental cell. Last column: $f_K$ from the six-site couplings published in Ref.~\cite{Winter2016}.}
\begin{ruledtabular}
\footnotesize
\begin{tabular}{lrrrrrrc}
 & \multicolumn{3}{c}{$K$} & \multicolumn{3}{c}{$f_K$} & \\ \cline{2-4}\cline{5-7}
model & two & hex & bridge & two & hex & bridge & Winter \emph{et~al.}~\cite{Winter2016}\\ \hline
Na$_2$IrO$_3$ (W) & $-$23.94 & $-$19.97 & $-$16.75 & 0.97 & 0.87 & 0.83 & 0.84 \\
$\alpha$-RuCl$_3$ (W) & $-$8.60 & $-$7.73 & $-$6.68 & 0.56 & 0.50 & 0.45 & 0.45 \\
Na$_2$IrO$_3$ (PBE) & $-$25.95 & $-$20.91 & $-$16.97 & 0.89 & 0.78 & 0.71 & -- \\
Na$_2$IrO$_3$ (exp) & $-$24.01 & $-$20.00 & $-$16.75 & 0.97 & 0.87 & 0.83 & -- \\
RuCl$_3$ (exp) & $-$8.36 & $-$7.51 & $-$6.46 & 0.53 & 0.48 & 0.42 & 0.45 \\
Li$_2$IrO$_3$ (exp) & $-$14.24 & $-$12.32 & $-$10.57 & 0.64 & 0.57 & 0.53 & 0.52 \\
\end{tabular}
\end{ruledtabular}
\end{table}

\subsection*{S2. Six-site clusters of all relaxed honeycomb compounds}

\begin{table}[H]
\caption{\label{tab:sixall}Kitaev fraction and third-neighbour $J_3$ (meV) of all d$^5$ honeycomb compounds in their relaxed cells, for two-site clusters, the hexagon, and the six-site couplings (nearest neighbours from the bridge clusters, $J_2$ and $J_3$ from the hexagon), central parameters. The dagger marks compounds without published magnetic measurement or exchange couplings. The hyperhoneycombs are not in this table, because the bridge cluster is built for the honeycomb lattice.}
\begin{ruledtabular}
\begin{tabular}{lrrrrr}
 & \multicolumn{2}{c}{$J_3$} & \multicolumn{3}{c}{$f_K$} \\ \cline{2-3}\cline{4-6}
compound & two & six & two & hex & six \\ \hline
Na$_{3}$Li(RhO$_{3}$)$_{2}$$^\dagger$ & 0.5 & 2.8 & 0.94 & 0.86 & 0.84 \\
Na$_{3}$Li(IrO$_{3}$)$_{2}$ & 0.4 & 5.6 & 0.97 & 0.88 & 0.84 \\
$\alpha$-RuCl$_{3}$ & 0.8 & 2.7 & 0.88 & 0.85 & 0.83 \\
RuBr$_{3}$ & 1.0 & 3.5 & 0.92 & 0.85 & 0.83 \\
$\alpha$-Na$_{2}$IrO$_{3}$ & 1.3 & 8.0 & 0.93 & 0.83 & 0.77 \\
$\alpha$-Li$_{2}$RhO$_{3}$ & 0.7 & 3.0 & 0.92 & 0.81 & 0.76 \\
RuI$_{3}$ & 0.9 & 4.0 & 0.89 & 0.73 & 0.67 \\
Ag$_{3}$LiIr$_{2}$O$_{6}$ & 0.3 & 1.5 & 0.76 & 0.71 & 0.66 \\
K$_{2}$Mg(RhO$_{3}$)$_{2}$$^\dagger$ & 0.7 & 4.0 & 0.89 & 0.67 & 0.55 \\
K$_{2}$Ca(RhO$_{3}$)$_{2}$$^\dagger$ & 2.1 & 7.1 & 0.83 & 0.57 & 0.45 \\
$\alpha$-Na$_{2}$RhO$_{3}$$^\dagger$ & 1.0 & 5.1 & 0.69 & 0.50 & 0.39 \\
Cu$_{3}$LiRh$_{2}$O$_{6}$$^\dagger$ & 0.5 & 0.8 & 0.37 & 0.35 & 0.33 \\
Ag$_{3}$LiRh$_{2}$O$_{6}$ & 0.7 & 1.2 & 0.32 & 0.28 & 0.26 \\
Na$_{2}$Mg(RhO$_{3}$)$_{2}$$^\dagger$ & 1.1 & 4.4 & 0.21 & 0.19 & 0.21 \\
$\alpha$-Li$_{2}$IrO$_{3}$ & 0.9 & 6.6 & 0.35 & 0.24 & 0.18 \\
K$_{3}$Na(RhO$_{3}$)$_{2}$$^\dagger$ & 0.5 & 4.8 & 0.36 & 0.22 & 0.15 \\
NaAg$_{3}$(RhO$_{3}$)$_{2}$$^\dagger$ & 0.8 & 2.2 & 0.05 & 0.04 & 0.03 \\
\end{tabular}
\end{ruledtabular}
\end{table}

\subsection*{S3. Structure benchmark}

Table~\ref{tab:bench} compares the measured structures of four compounds with PBE and with the relaxations described in
the Methods. Without spin-orbit coupling every functional dimerizes $\alpha$-Li$_2$IrO$_3$. With PBEsol+$U$ and spin-orbit
coupling the bridge angles are within \errSocMin\textdegree{} and +\errSocMax\textdegree{} of the measured ones, the
metal--metal distances within \errDsoc\,\%, and the band gaps in zigzag order are \gapSocLo--\gapSocHi\,eV.

\begin{table}[H]
\caption{\label{tab:bench}Benchmark of the structures. Lattice parameters of the conventional $C2/m$ cell (\AA, deg), mean nearest-neighbour M--M distance $d$ (\AA) and mean M--X--M bridge angle $\theta$ (deg). zz: zigzag order. Measured cells: Na$_2$IrO$_3$~\cite{Choi2012}, $\alpha$-RuCl$_3$~\cite{Cao2016} (and the cell of Ref.~\cite{Johnson2015}, whose positions come from a calculation), $\alpha$-Li$_2$IrO$_3$~\cite{Gretarsson2013}, Li$_2$RhO$_3$~\cite{Todorova2011,Shen2025} (lattice, $d$ and $\theta$ only).}
\begin{ruledtabular}
\footnotesize
\begin{tabular}{llcccccc}
compound & method & $a$ & $b$ & $c$ & $\beta$ & $d$ & $\theta$ \\ \hline
Na$_2$IrO$_3$ & measured & 5.427 & 9.395 & 5.614 & 109.04 & 3.132 & 98.46 \\
Na$_2$IrO$_3$ & PBE & 5.540 & 9.574 & 5.641 & 109.52 & 3.195 & 101.34 \\
Na$_2$IrO$_3$ & PBEsol+$U$, zz & 5.494 & 9.410 & 5.562 & 109.44 & 3.155 & 101.47 \\
Na$_2$IrO$_3$ & PBEsol+$U$, FM & 5.470 & 9.454 & 5.568 & 109.51 & 3.155 & 101.49 \\
Na$_2$IrO$_3$ & PBEsol+$U$+SOC, zz & 5.447 & 9.429 & 5.581 & 109.33 & 3.144 & 100.39 \\
Na$_2$IrO$_3$ & PBEsol+$U$+D3, zz & 5.466 & 9.338 & 5.489 & 109.49 & 3.135 & 101.07 \\
Na$_2$IrO$_3$ & r$^2$SCAN+rVV10, zz & 5.502 & 9.347 & 5.491 & 109.52 & 3.147 & 100.39 \\
$\alpha$-RuCl$_3$ & measured & 5.981 & 10.354 & 6.014 & 108.80 & 3.452 & 93.83 \\
$\alpha$-RuCl$_3$ & Ref.~\cite{Johnson2015} & 5.976 & 10.342 & 6.013 & 108.87 & 3.449 & 93.49 \\
$\alpha$-RuCl$_3$ & PBE & 6.080 & 10.522 & 6.610 & 106.26 & 3.509 & 95.21 \\
$\alpha$-RuCl$_3$ & PBEsol+$U$, zz & 5.916 & 10.455 & 6.282 & 107.57 & 3.450 & 94.14 \\
$\alpha$-RuCl$_3$ & PBEsol+$U$, FM & 5.983 & 10.305 & 6.285 & 107.67 & 3.445 & 93.88 \\
$\alpha$-RuCl$_3$ & PBEsol+$U$+SOC, zz & 5.998 & 10.417 & 6.351 & 107.62 & 3.468 & 94.80 \\
$\alpha$-RuCl$_3$ & PBEsol+$U$+D3, zz & 5.853 & 10.340 & 5.901 & 108.67 & 3.413 & 93.13 \\
$\alpha$-RuCl$_3$ & r$^2$SCAN+rVV10, zz & 5.724 & 10.303 & 6.047 & 107.00 & 3.370 & 91.02 \\
$\alpha$-Li$_2$IrO$_3$ & measured & 5.172 & 8.926 & 5.122 & 109.91 & 2.981 & 94.42 \\
$\alpha$-Li$_2$IrO$_3$ & PBEsol+$U$, zz & 5.259 & 8.408 & 5.137 & 110.09 & 2.600 & 79.95 \\
$\alpha$-Li$_2$IrO$_3$ & PBEsol+$U$, FM & 5.261 & 8.407 & 5.138 & 110.09 & 2.600 & 79.95 \\
$\alpha$-Li$_2$IrO$_3$ & PBEsol+$U$+SOC, zz & 5.153 & 8.907 & 5.079 & 109.84 & 2.972 & 94.33 \\
$\alpha$-Li$_2$IrO$_3$ & PBEsol+$U$+D3, zz & 5.221 & 8.355 & 5.056 & 109.84 & 2.580 & 79.58 \\
$\alpha$-Li$_2$IrO$_3$ & r$^2$SCAN+rVV10, zz & 5.260 & 8.421 & 5.115 & 110.10 & 2.600 & 79.68 \\
Li$_2$RhO$_3$ & measured & 5.120 & 8.850 & 5.103 & 109.61 & 2.953 & 93.72 \\
Li$_2$RhO$_3$ & PBE & 5.165 & 8.914 & 5.161 & 109.63 & 2.977 & 94.05 \\
Li$_2$RhO$_3$ & PBEsol+$U$, zz & 5.158 & 8.711 & 5.061 & 110.28 & 2.942 & 95.05 \\
Li$_2$RhO$_3$ & PBEsol+$U$, FM & 5.100 & 8.634 & 5.092 & 110.04 & 2.911 & 93.76 \\
Li$_2$RhO$_3$ & PBEsol+$U$+SOC, zz & 5.082 & 8.777 & 5.059 & 109.82 & 2.930 & 94.46 \\
Li$_2$RhO$_3$ & PBEsol+$U$+D3, zz & 5.119 & 8.624 & 4.992 & 110.22 & 2.916 & 94.40 \\
Li$_2$RhO$_3$ & r$^2$SCAN+rVV10, zz & 4.952 & 8.771 & 5.045 & 108.78 & 2.891 & 92.22 \\
\end{tabular}
\end{ruledtabular}
\end{table}

\subsection*{S4. Co$^{2+}$ compounds}

Table~\ref{tab:co} gives the couplings of the Co$^{2+}$ compounds in their PBE structures. The nine corner-sharing
bilayers are N\'eel antiferromagnets with $\fK \le \cornerFkMax$. Six of them are close to Heisenberg magnets. The three
Ba compounds (CsBa$_2$Co$_2$F$_9$, KBa$_2$Co$_2$F$_9$ and RbBa$_2$Co$_2$F$_9$) have an easy-plane XXZ form instead, with
\baPerp\,meV in the plane and \baPar\,meV along the normal of the layer. The exchange through the ligands depends on the
charge-transfer energy $\Delta_{pd}$ where its fitted value is low (CoTiO$_3$ goes from \ctiFit{} to \ctiC{} when
$\Delta_{pd}$ is raised to 7\,eV), and on the energy window of the $d$+$p$ model where the $d$ bands of another cation
lie near the ligand $p$ bands (CoAgF$_3$, HgCo$_2$F$_6$).

\begin{table}[H]
\caption{\label{tab:co}Couplings of the Co$^{2+}$ compounds in meV (means over the nearest-neighbour bonds; central parameters), with the ligand exchange of Ref.~\cite{Winter2022} on the edge-sharing bonds. $f_K^d$: without the ligand exchange. $f_K$: with it, and its uncertainty range in brackets, which includes the two other projections of the ligand exchange (Methods). $\theta$: mean Co--X--Co bridge angle. $\dagger$: no published magnetic measurement or exchange couplings. U: undetermined ($f_K$ spans more than 0.3). f: one Wannier fit only, of poor quality. NaCo$_2$F$_5$ (isotropic $J$ only) is left out. The last nine rows are the corner-sharing (111) bilayers, without ligand exchange.}
\begin{ruledtabular}
\begin{tabular}{llcrrrrrrccl}
compound & & $\theta$ (deg) & $J$ & $K$ & $\Gamma$ & $\Gamma'$ & $J_2$ & $J_3$ & $f_K^d$ & $f_K$ & \\ \hline
PbCo$_{2}$F$_{6}$ & $\dagger$ & 99.4 & $-$0.19 & $-$0.42 & 0.22 & 0.14 & 0.10 & 0.02 & 0.03 & 0.61 [0.07, 0.82] & U \\
BaCo$_{2}$F$_{6}$ & $\dagger$ & 99.8 & 0.66 & $-$0.76 & 0.40 & $-$0.18 & 0.04 & 0.01 & 0.05 & 0.48 [0.19, 0.69] & U \\
Co$_{2}$P$_{2}$O$_{7}$ & $\dagger$ & 101.9 & 0.50 & $-$1.59 & 0.25 & $-$0.24 & 0.04 & 0.73 & 0.37 & 0.38 [0.26, 0.47] &  \\
Co$_{2}$As$_{2}$O$_{7}$ & $\dagger$ & 104.0 & 5.48 & $-$0.81 & $-$1.95 & $-$1.37 & 0.23 & 0.42 & 0.25 & 0.26 [0.24, 0.32] &  \\
CoAgF$_{3}$ & $\dagger$ & 99.8 & 1.19 & $-$0.63 & 0.65 & 0.17 & 0.20 & 0.17 & 0.04 & 0.16 [0.09, 0.54] & U \\
Li$_{2}$Co$_{2}$TeO$_{6}$ & $\dagger$ & 91.6 & $-$1.88 & $-$0.68 & 0.72 & 0.54 & 0.17 & 3.26 & 0.15 & 0.14 [0.02, 0.39] & U \\
Li$_{3}$Co$_{2}$TaO$_{6}$ & $\dagger$ & 90.3 & $-$12.25 & 3.54 & 4.97 & 2.07 & 0.23 & 2.25 & 0.17 & 0.07 [0.04, 0.07] &  \\
Na$_{2}$Co$_{2}$TeO$_{6}$ &  & 92.3 & $-$2.25 & $-$0.55 & 0.83 & 0.67 & 0.26 & 3.34 & 0.07 & 0.07 [0.02, 0.15] &  \\
SrCo$_{2}$F$_{6}$ & $\dagger$ & 98.4 & $-$0.74 & $-$0.27 & 0.65 & 0.19 & 0.03 & 0.02 & 0.02 & 0.07 [0.00, 0.57] & U \\
CoTiO$_{3}$ &  & 90.1 & $-$6.04 & 1.84 & 3.19 & 1.19 & 0.45 & 0.16 & 0.32 & 0.07 [0.03, 0.09] &  \\
Na$_{3}$Co$_{2}$TaO$_{6}$ & $\dagger$ & 91.8 & $-$8.09 & 2.10 & 3.58 & 1.63 & 0.22 & 2.14 & 0.16 & 0.05 [0.02, 0.09] &  \\
BaCo$_{2}$(PO$_{4}$)$_{2}$ &  & 84.1 & $-$11.84 & 2.85 & 2.39 & 1.80 & 0.21 & 3.12 & 0.07 & 0.05 [0.03, 0.05] &  \\
BaCo$_{2}$(AsO$_{4}$)$_{2}$ &  & 88.2 & $-$9.98 & 2.37 & 2.83 & 1.41 & 0.28 & 3.79 & 0.07 & 0.04 [0.03, 0.04] &  \\
KCoGe$_{2}$O$_{5}$F & $\dagger$ & 100.9 & 1.47 & 0.40 & 1.30 & 1.54 & 0.25 & 0.05 & 0.06 & 0.04 [0.02, 0.79] & U \\
CoTeO$_{3}$ & $\dagger$ & 90.8 & $-$2.59 & 0.86 & 1.39 & 0.77 & 2.67 & 2.58 & 0.05 & 0.03 [0.00, 0.09] &  \\
Li$_{3}$Co$_{2}$SbO$_{6}$ &  & 91.1 & $-$5.89 & 0.87 & 2.29 & 1.39 & 0.08 & 2.19 & 0.06 & 0.03 [0.01, 0.06] &  \\
Ag$_{2}$Co$_{2}$TeO$_{6}$ & $\dagger$ & 94.1 & $-$1.82 & $-$0.05 & 0.57 & 0.41 & 0.48 & 3.27 & 0.01 & 0.01 [0.01, 0.03] &  \\
HgCo$_{2}$F$_{6}$ & $\dagger$ & 98.9 & 1.06 & $-$0.16 & $-$0.25 & $-$0.70 & 0.37 & 0.65 & 0.00 & 0.01 [0.00, 0.02] & f \\
Na$_{3}$Co$_{2}$BiO$_{6}$ & $\dagger$ & 94.8 & $-$10.30 & $-$0.31 & 3.46 & 3.28 & 0.02 & 1.53 & 0.08 & 0.01 [0.00, 0.03] &  \\
Ag$_{3}$Co$_{2}$SbO$_{6}$ &  & 95.6 & $-$1.47 & $-$0.31 & 0.49 & 0.41 & 0.46 & 3.11 & 0.01 & 0.01 [0.00, 0.03] &  \\
CaCo$_{2}$F$_{6}$ & $\dagger$ & 97.0 & $-$2.33 & 0.22 & 1.11 & 0.66 & 0.02 & 0.05 & 0.18 & 0.01 [0.00, 0.03] &  \\
AlCo$_{2}$SbO$_{6}$ & $\dagger$ & 90.1 & $-$4.06 & 0.37 & 1.50 & 1.09 & 0.19 & 0.70 & 0.03 & 0.01 [0.00, 0.02] &  \\
CoGeO$_{3}$ & $\dagger$ & 88.6 & $-$3.67 & 0.24 & 1.24 & 1.05 & 0.32 & 0.93 & 0.02 & 0.00 [0.00, 0.02] &  \\
Na$_{3}$Co$_{2}$SbO$_{6}$ &  & 92.7 & $-$4.12 & 0.23 & 1.71 & 1.06 & 0.16 & 2.33 & 0.01 & 0.00 [0.00, 0.03] &  \\
K$_{3}$Co$_{2}$HgF$_{9}$ & $\dagger$ & -- & 13.55 & 1.10 & $-$1.41 & $-$1.44 & 2.45 & 0.06 & 0.01 & 0.01 [0.00, 0.01] &  \\
K$_{3}$CaCo$_{2}$F$_{9}$ & $\dagger$ & -- & 13.79 & 0.99 & $-$1.28 & $-$1.27 & 0.10 & 0.00 & 0.01 & 0.01 [0.00, 0.01] &  \\
Rb$_{3}$CaCo$_{2}$F$_{9}$ & $\dagger$ & -- & 13.02 & 0.84 & $-$0.79 & $-$0.81 & 0.09 & 0.00 & 0.00 & 0.00 [0.00, 0.01] &  \\
K$_{3}$Co$_{2}$PbF$_{9}$ & $\dagger$ & -- & 12.33 & 0.70 & $-$0.97 & $-$0.93 & 0.11 & 0.00 & 0.00 & 0.00 [0.00, 0.01] &  \\
CaTl$_{3}$Co$_{2}$F$_{9}$ & $\dagger$ & -- & 12.24 & 0.67 & $-$1.07 & $-$1.02 & 0.13 & 0.01 & 0.00 & 0.00 [0.00, 0.01] &  \\
Cs$_{3}$Co$_{2}$PbF$_{9}$ & $\dagger$ & -- & 10.60 & 0.51 & $-$0.67 & $-$0.72 & 0.11 & 0.00 & 0.00 & 0.00 [0.00, 0.00] &  \\
CsBa$_{2}$Co$_{2}$F$_{9}$ & $\dagger$ & -- & 8.52 & 0.49 & $-$7.33 & $-$6.97 & 0.24 & 0.00 & 0.00 & 0.00 [0.00, 0.00] &  \\
RbBa$_{2}$Co$_{2}$F$_{9}$ & $\dagger$ & -- & 8.59 & 0.46 & $-$7.31 & $-$6.98 & 0.28 & 0.00 & 0.00 & 0.00 [0.00, 0.00] &  \\
KBa$_{2}$Co$_{2}$F$_{9}$ & $\dagger$ & -- & 8.64 & 0.45 & $-$7.32 & $-$6.99 & 0.30 & 0.00 & 0.00 & 0.00 [0.00, 0.00] &  \\
\end{tabular}
\end{ruledtabular}
\end{table}

\end{document}